\documentclass[aps,pre,reprint,amsmath,amssymb,floatfix,nofootinbib]{revtex4-2}
\usepackage{graphicx}
\usepackage[hidelinks]{hyperref}

\begin{document}

\title{Effect of one additional coefficient on closed-form series approximations \mbox{for lattice spin models}}
\author{Fumihiro Imoto}
\email{fumihiro.imo@gmail.com}
\noaffiliation
\begin{abstract}
We derive the change in the estimated pressure of a lattice spin model when one more coefficient becomes available in a temperature expansion. For closed forms that match the known series and incorporate prescribed critical powers, the change factors into the signed prediction error and a positive function. Its derivatives determine the changes in energy and specific heat. On the square lattice we bound the errors in critical pressure and singular amplitude in terms of the last increment. On the simple-cubic lattice a fifth critical power nearly halves the prediction error at order 32. Across five couplings in the ordered phase, the root-mean-square energy sensitivity increases by a factor of 11.16, giving a 5.74-fold increase in the root-mean-square energy change.
\end{abstract}
\maketitle

\section{Introduction}

\begin{figure}[t]
\centering\includegraphics[width=.95\columnwidth]{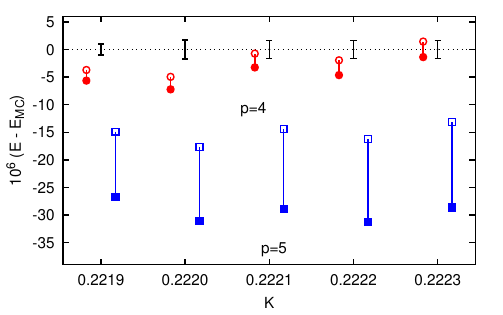}
\caption{Energy of the simple-cubic Ising model in the ordered phase near the transition, relative to Monte Carlo values $E_{\rm MC}$~\cite{h12bulk}, in units of $10^{-6}$. Here $K=J/(k_{\rm B}T)$ and $E$ is minus the energy per spin in units of $J$. Each estimate comes from a closed form for the pressure that matches the low-temperature series and contains $p$ prescribed singular powers at the critical point. Red circles denote $p=4$ and blue squares $p=5$. Each vertical segment joins the estimates obtained with the series through order 31 (open symbols) and order 32 (filled symbols). Symbols are displaced horizontally for clarity. Black bars on the dotted zero line give the Monte Carlo uncertainties. Section~\ref{sec:cubic} defines the remaining settings, $N=23$ and $\eta=1$.}
\label{fig:opening}
\end{figure}

High- and low-temperature series give the pressure of a lattice spin system far from its critical point. Near the transition we often judge a continuation by its prediction of the next coefficient. Figure~\ref{fig:opening} illustrates a difficulty with this practice for the simple-cubic Ising model. Each approximation there is a closed form for the pressure with four or five prescribed singular powers at the critical point. The vertical segments show the change in energy when we extend the low-temperature series from order 31 to 32. The longer segments belong to the approximation that predicts the new coefficient more accurately. We trace this effect to the way the last few coefficients determine the specific-heat amplitude.

Li, Li, Qi, and Sun (LLQS)~\cite{r19} continued the specific heat $C$ per spin in units of Boltzmann's constant $k_{\rm B}$ by applying Pad\'e approximation to a derivative of $C/K^2$. Here $K=J/(k_{\rm B}T)$ for exchange energy $J$ and temperature $T$. On the simple-cubic lattice the interval $0.217<K<0.227$ contains the critical coupling $K_{\rm c}$ and all five energies in Fig.~\ref{fig:opening}, but none of the 50 specific heats used for comparison. The energies probe the integral of $C/K^2$ inside this gap.

The last few series coefficients have long been used to estimate critical amplitudes~\cite{sykes,transfer}. Differential approximants also locate singularities~\cite{gj,r4}. In spin systems Bernu and Misguich~\cite{bernu} interpolated the entropy as a function of energy, and Gonzalez \textit{et al.}~\cite{gonzalez21,gonzalez23} subtracted a singular term from the specific heat before continuing the remainder by Pad\'e approximation. We prescribe the critical point and exponents in a closed form that incorporates information at both ends of the interval~\cite{barlow,bar17}. This lets us vary the series order and the number of singular terms independently. Adding a coefficient gives the sensitivity function of Sec.~\ref{sec:update}. Adding a singular power at fixed order extrapolates the specific-heat amplitude from two successive estimates. We examine these operations on the square and simple-cubic lattices. In Sec.~\ref{sec:dft} we apply the same calculation to a gradient expansion for which the behavior at large gradients is a modeling choice.

\section{Closed forms that reproduce the known coefficients}\label{sec:fit}
For spins $s_i=\pm1$ on $V$ sites let $\mathcal H=-J\sum_{\langle ij\rangle}s_i s_j$ with $J>0$, counting each nearest-neighbor bond once. From the partition function $Z_V$ we define
\begin{equation}
 \psi=\lim_{V\to\infty} V^{-1}\log Z_V,\quad
 E=\partial_K\psi,\quad C=K^2\partial_K^2\psi .
 \label{eq:thermo}
\end{equation}
The energy and specific heat per spin are $-J E$ and $k_{\rm B}C$. In the high- and low-temperature phases ($+$ and $-$), choose $w$ to run from zero at $T=\infty$ and $T=0$, respectively, to unity at the transition. After subtracting known terms from the reduced pressure $\psi$, we have
\begin{equation}
 f(w)=\sum_{k=0}^n q_k w^k+\mathrm{O}(w^{n+1})
 \label{eq:input}
\end{equation}
at $w=0$. At the other end, $t=1-w=0$, we prescribe the first $r_0$ terms of the regular part,
\begin{equation}
 R(t)=\sum_{i=0}^{r_0-1}d_i t^i .
 \label{eq:regular}
\end{equation}
We set $r_0=0$ for a free regular part and $r_0=3$ when joining two phases. The coefficient $d_2$ then describes the curvature after removal of the singular terms.

Let $\Lambda=(\lambda_0,\ldots,\lambda_{p-1})$ be a list of distinct positive noninteger exponents in increasing order. Each $t^{\lambda_j}$ represents one singular term, so $p$ counts these terms. For $n\ge p$ set $b=n-p+r_0$ and seek
\begin{equation}
 P_{n,p}(w)=R(t)+\sum_{k=r_0}^{b}a_k t^k
              +\sum_{j=0}^{p-1}c_j t^{\lambda_j}.
 \label{eq:ansatz}
\end{equation}
We determine all $n+1$ unknowns by matching Eq.~\eqref{eq:input}, keeping $w$, $\Lambda$, and $R$ fixed as $n$ changes.

Define $g_k(\lambda)=(-1)^k\binom{\lambda}{k}$ and let $\mathcal{T}_n$ retain the terms through $w^n$ at zero. For the cases $p\ge r_0$ used below, Eq.~\eqref{eq:ansatz} is equivalently
\begin{equation}
 P_{n,p}=\mathcal{T}_n f+\sum_{j=0}^{p-1}c_j
 \left[t^{\lambda_j}-\mathcal{T}_n t^{\lambda_j}\right].
 \label{eq:tail}
\end{equation}
Each bracket starts at order $w^{n+1}$. We choose the $c_j$ so that $\mathcal T_n f-\sum_j c_j\mathcal T_n t^{\lambda_j}$ has degree at most $b$ and begins with $R(t)$ at $t=0$.

For example, suppose we know $q_0,q_1,q_2$ and expect $f''(w)$ to vary as $t^{-1/2}$ near $w=1$. With $r_0=0$ and one singular term $t^{3/2}$ the closed form is
\begin{align}
 P_{2,1}&=q_0+q_1w+q_2w^2+\tfrac83 q_2 J_1(w),\nonumber\\
 J_1(w)&=t^{3/2}-1+\tfrac32w-\tfrac38w^2 .
 \label{eq:example}
\end{align}
The multiplier is fixed by requiring the polynomial in Eq.~\eqref{eq:ansatz} to have degree one. Since $J_1(w)=w^3/16+\mathrm{O}(w^4)$, the prediction for $q_3$ is $q_2/6$. When $q_3$ becomes available we add $16(q_3-q_2/6)J_1(w)$ to $P_{2,1}$. The first three coefficients remain unchanged.

For uniqueness, introduce the set of $n+1$ exponents
\begin{equation}
 \mathcal{L}_{n,p}=\Lambda\cup\{r_0,r_0+1,\ldots,b\}.
 \label{eq:nodes}
\end{equation}
The matching matrix has entries $g_k(a)$ for $0\le k\le n$ and $a\in\mathcal L_{n,p}$. It is invertible because the $g_k$ form a basis of polynomials of degree at most $n$ and the $n+1$ nodes are distinct.

\section{Exact relations between successive truncations}\label{sec:update}
\subsection{One additional coefficient}
For $n>p$ define the signed prediction error
\begin{equation}
 \varepsilon_{n,p}=q_n-[w^n]P_{n-1,p}(w),
 \label{eq:eps}
\end{equation}
where $[w^n]$ extracts a Taylor coefficient. The data in Eq.~\eqref{eq:regular} cancel when we subtract two successive approximants at fixed $p$.

\textit{Proposition 1.} Adding the coefficient $q_n$ changes the approximant by
\begin{align}
 P_{n,p}-P_{n-1,p}&=\varepsilon_{n,p}\,\Phi_{n,p}(w),\label{eq:update}\\
 \Phi_{n,p}(w)&=n!\sum_{a\in\mathcal{L}_{n,p}}
 \frac{t^a}{\prod_{a'\in\mathcal{L}_{n,p}\setminus\{a\}}(a'-a)} .
 \label{eq:response}
\end{align}
We call $\Phi_{n,p}$ the sensitivity function. It is positive for $0<w<1$, so the pressure changes in the direction of the signed prediction error throughout the phase.

The sum in Eq.~\eqref{eq:response} is proportional to a divided difference in the exponent, related to the Gelfond--Bernstein basis~\cite{gelfond}.

\textit{Proof.} Write $\tau=-\log t$. By partial fractions, the Laplace transform in $\tau$ of Eq.~\eqref{eq:response}, with transform variable $\xi_{\rm L}$, is
\begin{equation}
 \int_0^\infty e^{-\xi_{\rm L}\tau}\Phi_{n,p}(1-e^{-\tau})\,\mathrm{d} \tau
 =\frac{n!}{\prod_{a\in\mathcal{L}_{n,p}}(\xi_{\rm L}+a)},\quad \xi_{\rm L}>0.
 \label{eq:laplace}
\end{equation}
Consequently $\Phi_{n,p}$ is $n!$ times the convolution of $n+1$ functions $e^{-a\tau}$ on $\tau \ge0$. Each convolution with another exponential integrates a positive function over $(0,\tau)$. Near zero, convolving $\tau^k/k!+\mathrm{O}(\tau^{k+1})$ with one exponential gives $\tau^{k+1}/(k+1)!+\mathrm{O}(\tau^{k+2})$. Hence $\Phi_{n,p}=\tau^n+\mathrm{O}(\tau^{n+1})=w^n+\mathrm{O}(w^{n+1})$. The difference on the left of Eq.~\eqref{eq:update} belongs to the span of the same powers and has exactly the required coefficients through order $n$. Uniqueness completes the proof.

For a temperature series, the changes in $E$ and $C$ are $\varepsilon_{n,p}\partial_K\Phi_{n,p}$ and $\varepsilon_{n,p}K^2\partial_K^2\Phi_{n,p}$. With $r_0=3$, $\Phi_{n,p}$ vanishes at both ends. Its interior maximum forces the energy change to reverse sign for a nonzero prediction error.

\subsection{Adding a singular term at fixed series order}
Append an exponent $\lambda_p$ to $\Lambda$ and fix the series order at $n\ge p+1$. The polynomial in $P_{n,p+1}$ has degree at most $b-1$, just as in $P_{n-1,p}$. Applying the preceding proof to these two approximants gives
\begin{equation}
 P_{n,p+1}-P_{n-1,p}=\varepsilon_{n,p}\,\Phi_{n,p+1}.
 \label{eq:cross}
\end{equation}
In Eq.~\eqref{eq:laplace}, the only change in the denominator is the replacement of $b$ by $\lambda_p$. Subtracting the two rational functions and inverting yields
\begin{equation}
 \Phi_{n,p+1}-\Phi_{n,p}
 =\frac{b-\lambda_p}{n+1}\Phi_{n+1,p+1}.
 \label{eq:diff}
\end{equation}
Thus at fixed order the change is
\begin{equation}
 P_{n,p+1}-P_{n,p}=\varepsilon_{n,p}\,\frac{b-\lambda_p}{n+1}\Phi_{n+1,p+1}.
 \label{eq:extra}
\end{equation}
For $\lambda_p<b$ the additional singular term increases the sensitivity to the last coefficient at every interior point. Comparing the coefficients of $w^{n+1}$ in the two approximants gives
\begin{equation}
 \varepsilon_{n+1,p+1}=\varepsilon_{n+1,p}
 -\frac{b-\lambda_p}{n+1}\varepsilon_{n,p} .
 \label{eq:difference}
\end{equation}
For large $n$ the multiplier approaches unity, so the new prediction error approaches a first difference of the old errors. Its sensitivity to an alternating contribution depends on the choice of series variable.

\subsection{Extrapolation of the critical amplitude}
Take $r_0=3$, $1<\lambda_0=2-\alpha<2<\lambda_1$, and let $t=\gamma(K/K_{\mathrm{c}}-1)+\mathrm{O}((K/K_{\mathrm{c}}-1)^2)$ on the ordered side, with $\gamma>0$. Here $\alpha$ is the specific-heat exponent. Write $C\sim A_{-,n,p}(K/K_{\mathrm{c}}-1)^{-\alpha}$. Differentiating the leading power twice gives
\begin{equation}
 A_{-,n,p}=\lambda_0(\lambda_0-1)\gamma^{\lambda_0}c_0.
 \label{eq:amp}
\end{equation}
The coefficient of $t^{\lambda_0}$ in $\Phi_{n,p}$ is
\begin{equation}
 W_{n,p}=\frac{n!\,\Gamma(3-\lambda_0)}
 {\Gamma(n-p+4-\lambda_0)\prod_{j=1}^{p-1}(\lambda_j-\lambda_0)} .
 \label{eq:W}
\end{equation}
It grows as $n^{p-1-\alpha}$ for fixed exponents. In particular,
\begin{equation}
 A_{-,n,p}-A_{-,n-1,p}=\lambda_0(\lambda_0-1)\gamma^{\lambda_0}W_{n,p}\varepsilon_{n,p} .
 \label{eq:increment}
\end{equation}
We write $A_{n,p}=A_{-,n,p}$ for brevity. Combining Eqs.~\eqref{eq:update} and \eqref{eq:cross} gives the exact extrapolation
\begin{align}
 A_{n,p+1}&=A_{n,p}+(R_{n,p}-1)
 (A_{n,p}-A_{n-1,p}),\label{eq:extrap}\\
 R_{n,p}&=\frac{W_{n,p+1}}{W_{n,p}}
         =\frac{b-\lambda_0}{\lambda_p-\lambda_0}.
 \label{eq:ratio}
\end{align}
This is a two-point generalized Richardson extrapolation~\cite{ford}. It eliminates an error proportional to $G_m=\Gamma(m-p+4-\lambda_p)/\Gamma(m-p+4-\lambda_0)$ at $m=n-1,n$, since $G_n/G_{n-1}=(b-\lambda_p)/(b-\lambda_0)$.

The extrapolation acts differently on smooth and alternating errors. Let $A_-$ be a proposed limit, $e_{n,p}=A_{n,p}-A_-$, and $\delta=\lambda_p-\lambda_0$. If $e_{n,p}=\beta_{\rm a} n^{-\mu}+\beta_{\rm b} n^{-\mu-1}+\mathrm{O}(n^{-\mu-2})$ with $\mu>0$, the difference of consecutive errors starts with $-\mu \beta_{\rm a} n^{-\mu-1}$. By Eq.~\eqref{eq:extrap},
\begin{equation}
 e_{n,p+1}=\beta_{\rm a}(1-\mu/\delta)n^{-\mu}
               +\mathrm{O}(n^{-\mu-1}).
 \label{eq:smooth}
\end{equation}
The leading term cancels when $\mu=\delta$. For an alternating contribution of the form $e_{n,p}=(-1)^n \beta_{\rm a} n^{-\mu}+\mathrm{O}(n^{-\mu-1})$, Eq.~\eqref{eq:extrap} gives
\begin{equation}
 e_{n,p+1}=(-1)^n\frac{2\beta_{\rm a}}{\delta}n^{1-\mu}
               +\mathrm{O}(n^{-\mu}).
 \label{eq:alternating}
\end{equation}
For $\beta_{\rm a}\ne0$ and $0<\mu\le1$ this alternating error prevents the extrapolated amplitude from converging. Such algebraic decay is characteristic of a contribution from $w=-1$ on the circle of convergence.

For an error proportional to $(-\chi)^n$, $0<\chi<1$, Eq.~\eqref{eq:extrap} multiplies the error by $1+(R_{n,p}-1)(1+\chi^{-1})$. This factor grows linearly with $n$.

\subsection{Error due to an omitted term}

\textit{Proposition 2.} Suppose the target contains an additional term $t^\sigma$ with $\sigma>0$ outside $\mathcal{L}_{n,p}$, and that this term contributes nothing to the prescribed regular coefficients. Its contribution to $f-P_{n,p}$ is
\begin{align}
 H_\sigma(t)&=t^\sigma-\sum_{a\in\mathcal{L}_{n,p}}L_a(\sigma)t^a,
 \label{eq:H}\\
 L_a(\sigma)&=\prod_{a'\in\mathcal{L}_{n,p}\setminus\{a\}}
       \frac{a'-\sigma}{a'-a}.\label{eq:L}
\end{align}
Indeed, polynomial interpolation gives $\sum_a L_a(\sigma)g_k(a)=g_k(\sigma)$ for every $k\le n$. The second term of Eq.~\eqref{eq:H} is therefore exactly the approximant for the omitted term. Equivalently, with $\Lambda$ augmented by $\sigma$ in the sensitivity function on the right,
\begin{equation}
 H_\sigma(t)=
 \frac{\prod_{a'\in\mathcal{L}_{n,p}}(a'-\sigma)}{(n+1)!}
 \Phi_{n+1,p+1}(1-t).
 \label{eq:omitted}
\end{equation}
For $r_0=3$ the bias in $c_0$ due to an omitted noninteger power with $\sigma>\lambda_0$ is $L_{\lambda_0}(\sigma)=\mathrm O(n^{\lambda_0-\sigma})$, by writing the product over integer nodes as a ratio of gamma functions.

At fixed $q_k$, increasing $d_i$ by $\delta d_i$ changes $P_{n,p}$ by $\delta d_i H_i(t)$. This function has the required regular term and vanishes through order $n$ at $w=0$. The change in $c_0$ is $-\delta d_i L_{\lambda_0}(i)$, of order $n^{2-\alpha-i}$ for fixed $\delta d_i$ and $i=0,1,2$.

\subsection{Scaling of the sensitivity function}
To follow the effect of adding a coefficient as the order increases, we examine distances from the transition of order $1/n$ in $w$. For fixed $p\ge1$ set $x=nt$ and
$h_j=1/\prod_{i\ne j}(\lambda_i-\lambda_j)$, where the product runs over $\Lambda$. For each $x>0$,
\begin{align}
 n^{r_0-p}\Phi_{n,p}(1-x/n)&\longrightarrow F_{r_0,p}(x),\label{eq:limit}\\
 F_{r_0,p}(x)&=\sum_{j=0}^{p-1}h_j x^{\lambda_j}
       \Gamma(r_0-\lambda_j,x).
 \label{eq:F}
\end{align}
Here $\Gamma(v,x)=\int_x^\infty \upsilon^{v-1}e^{-\upsilon}\mathrm{d} \upsilon$ is finite even for negative $v$.

To see how this scale arises, first convolve only the integer nodes in Eq.~\eqref{eq:laplace}. Their inverse transform without the factor $n!$ is $e^{-r_0\tau}(1-e^{-\tau})^{n-p}/(n-p)!$, as one verifies by expanding the binomial. The remaining nodes give $\sum_j h_j e^{-\lambda_j \tau}$. In the convolution of these two functions, the substitution $\upsilon=xe^s$, with $s$ the argument of the latter sum, gives the exact finite-order formula
\begin{align}
 &n^{r_0-p}\Phi_{n,p}(1-x/n)=\frac{n!}{(n-p)!\,n^p}
 \sum_j h_j x^{\lambda_j}\nonumber\\[-2pt]
 &\hspace{12mm}\times
 \int_x^n \upsilon^{r_0-\lambda_j-1}(1-\upsilon/n)^{n-p}\mathrm{d} \upsilon .
 \label{eq:finite}
\end{align}
For $n\ge2p$ the weight is bounded by $e^{-\upsilon/2}$. On every finite interval it tends uniformly to $e^{-\upsilon}$, and the part above a large fixed $\upsilon$ is bounded by an exponentially decaying integral. Differentiating the lower limit gives the same convergence for the first two $x$ derivatives on closed intervals inside $x>0$.

\begin{figure}[tb]
\includegraphics[width=\columnwidth]{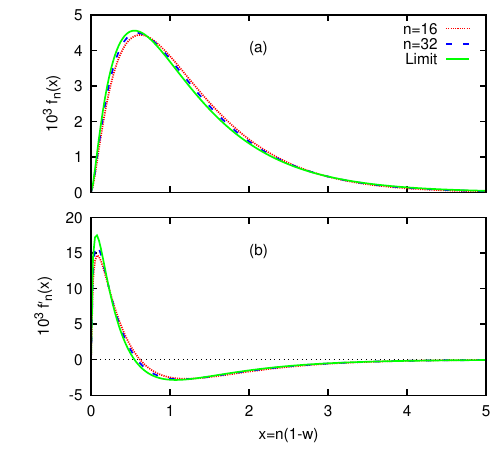}
\caption{Scaled sensitivity function of Eq.~\eqref{eq:response} for one low-temperature coefficient, plotted against $x=n(1-w)$ for $r_0=3$ and the five exponents $1.88991292$, $2.41401292$, $2.88991292$, $3.41401292$, and $3.88991292$. (a) $f_n(x)=n^{-2}\Phi_{n,5}(1-x/n)$ and (b) its derivative $f'_n(x)$, both multiplied by $10^3$. The red dotted and blue dashed curves correspond to $n=16$ and $32$, respectively. The green solid curves, labeled Limit, give $F_{3,5}$ of Eq.~\eqref{eq:F} and its derivative in the limit $n\to\infty$. The dotted line in (b) marks zero.}
\label{fig:response}
\end{figure}

At $r_0=3$, the changes in pressure, energy, and specific heat per unit $\varepsilon_{n,p}$ consequently have scales $n^{p-3}$, $n^{p-2}$, and $n^{p-1}$ in a window of width $\mathrm{O}(1/n)$ in $K$ (Fig.~\ref{fig:response}). The leading functions are $F_{3,p}$, $(\gamma/K_{\mathrm{c}})F'_{3,p}$, and $\gamma^2 F''_{3,p}$, respectively.

For the single omitted noninteger power of Eq.~\eqref{eq:omitted}, the prefactor is of order $n^{r_0-p-1-\sigma}$. Applying Eq.~\eqref{eq:limit} with $p+1$ singular terms, we obtain pressure, energy, and specific-heat errors of orders $n^{-\sigma}$, $n^{1-\sigma}$, and $n^{2-\sigma}$. For this remainder, the prefactor thus cancels the dependence of the rates on $p$.

\section{Error bounds for the square-lattice Ising model}\label{sec:profile}
\subsection{Critical pressure and leading singular amplitude}\label{sec:square}
For the square lattice the exact pressure gives an independent check on the error estimated from two successive approximants. Put $w=4\tanh^2(2K)\operatorname{sech}^2(2K)$. The series for the exact pressure~\cite{onsager,viswa} reads
\begin{align}
 f(w)&=\psi-\log(2\cosh 2K)=\sum_{k\ge1}q_k w^k,\nonumber\\
 q_k&=-\frac{1}{4k}\frac{\binom{2k}{k}^2}{16^k}.
 \label{eq:square}
\end{align}
Here $t=(1-2\tanh^2 2K)^2$ has a quadratic zero at $K_{\mathrm{c}}=\log(1+\sqrt2)/2$. Thus $t\log t$ in the pressure produces a term proportional to $\log|K-K_{\rm c}|$ in the specific heat.

Take $r_0=0$ and add $t^j\log t$ for $j=1,\ldots,p$ to a polynomial of degree $n-p$. For $n\ge2p$ each such term comes from letting a second exponent approach an integer already present, using
\begin{equation}
 \lim_{\lambda\to j}\frac{t^\lambda-t^j}{\lambda-j}=t^j\log t .
\end{equation}
The linear system stays nonsingular in this basis. A polynomial of degree at most $n$ vanishing at all the integer nodes and with zero derivative at all $p$ repeated nodes has $n+1$ zeros counted with multiplicity. The convolution proof and Eqs.~\eqref{eq:cross}--\eqref{eq:difference} therefore carry over with repeated factors.

Denote the estimated critical pressure by $U_{n,p}$ and the coefficient of $t\log t$ by $V_{n,p}$. At $n>2p$ the simple pole at $\xi_{\rm L}=0$ and the double pole at $\xi_{\rm L}=-1$ in Eq.~\eqref{eq:laplace} give
\begin{align}
 U_{n,p}-U_{n-1,p}&=\binom np\varepsilon_{n,p},\label{eq:U}\\
 V_{n,p}-V_{n-1,p}&=p(n-p)\binom np\varepsilon_{n,p} .
 \label{eq:V}
\end{align}
For example, the coefficient of $(\xi_{\rm L}+1)^{-2}$ is $-n!/[(n-p-1)!(p-1)!]$, and its inverse transform contains $\tau e^{-\tau}=-t\log t$.

These expressions give convergence rates for the exact input~\eqref{eq:square}. Start with $\varepsilon_{n,0}=q_n$. Stirling's expansion gives $q_n=-1/(4\pi n^2)+\mathrm{O}(n^{-3})$ and an expansion to any fixed order in $1/n$. On adding $t^{p+1}\log t$ the multiplier in Eq.~\eqref{eq:difference} is $1-(2p+2)/(n+1)$. If $\varepsilon_{n,p}$ starts at order $n^{-2p-2}$, the difference cancels the terms of orders $n^{-2p-2}$ and $n^{-2p-3}$. Induction therefore gives $\varepsilon_{n,p}=\mathrm{O}(n^{-2p-2})$ for fixed $p$. Summing the bounds from Eqs.~\eqref{eq:U} and \eqref{eq:V} from $n+1$ onward yields
\begin{align}
 U_{n,p}-\psi(K_{\mathrm{c}})&=\mathrm{O}(n^{-p-1}),\nonumber\\
 V_{n,p}+1/(4\pi)&=\mathrm{O}(n^{-p}),\quad p\ge1 .
 \label{eq:sqrates}
\end{align}
To identify the limits, use Eq.~\eqref{eq:cross}. Increasing $p$ to $p+1$ changes $U_{n-1,p}$ by $\binom n{p+1}\varepsilon_{n,p}$, which tends to zero even at $p=0$. The analogous change in $V$ is $\mathrm{O}(n^{-p})$ for $p\ge1$. The pressure thus has the limit of the original series, and the single-term result $V_{n,1}=n(n-1)q_n$ fixes the amplitude limit for every $p\ge1$.

\begin{table}[tb]
\caption{Absolute errors for the square lattice in the critical pressure $U$ and the coefficient $V$ of $t\log t$. The exact pressure is $\frac12\log 2+2G/\pi$, where $G$ is Catalan's constant. We evaluated the series contributions and their changes as rational numbers before adding the known regular term and comparing with the exact limits.}
\label{tab:square}
\begin{ruledtabular}
\begin{tabular}{crcc}
$p$ & $n$ & $|U_{n,p}-\psi(K_{\mathrm{c}})|$ & $|V_{n,p}+1/(4\pi)|$\\\hline
1 & 32  & $4.86\times10^{-5}$ & $3.09\times10^{-3}$\\
1 & 128 & $3.04\times10^{-6}$ & $7.76\times10^{-4}$\\
1 & 512 & $1.90\times10^{-7}$ & $1.94\times10^{-4}$\\
4 & 32  & $2.34\times10^{-8}$ & $3.37\times10^{-6}$\\
4 & 128 & $1.86\times10^{-11}$ & $1.16\times10^{-8}$\\
4 & 512 & $1.72\times10^{-14}$ & $4.39\times10^{-11}$\\
\end{tabular}
\end{ruledtabular}
\end{table}

\textit{Proposition 3.} For the square-lattice series~\eqref{eq:square}, let $p\ge1$ and $n>2p$. Denote the decreases in the two estimates by
\begin{align}
 d^U_{n,p}&=U_{n-1,p}-U_{n,p},\nonumber\\
 d^V_{n,p}&=V_{n-1,p}-V_{n,p}.
 \label{eq:decreases}
\end{align}
Both are strictly positive. With $\psi_c=\psi(K_{\mathrm c})$, the remaining errors satisfy
\begin{align}
 \frac{n-2p-1}{p+1}
 &\le\frac{U_{n,p}-\psi_c}{d^U_{n,p}}\le\frac{n-p}{p+1},
 \label{eq:pressbounds}\\
 \frac{n-2p}{p}
 &\le\frac{V_{n,p}+1/(4\pi)}{d^V_{n,p}}
 \le\frac{n-p+1/2}{p}.
 \label{eq:ampbounds}
\end{align}

The central binomial coefficients in Eq.~\eqref{eq:square} give a positive moment representation (Appendix~\ref{app:bounds}) related to the Stieltjes representation of $1-4wf'(w)$~\cite{karp12}. At $n=512$, $p=4$, the pressure decreases by $1.7000\times10^{-16}$. Equation~\eqref{eq:pressbounds} bounds the remaining error between $100.6$ and $101.6$ times this decrease. The unrounded error underlying Table~\ref{tab:square} gives a factor of $101.466$.

\subsection{Critical energy from the low-temperature series}
In Eq.~\eqref{eq:square} the quadratic zero of $t$ fixes $E_c=\sqrt2$ for every approximant built from $t^j\log t$. To test the energy prediction we therefore return to the ordinary low-temperature variable $y=e^{-4K}$ and put $w_{\rm L}=y/(3-2\sqrt2)$. The transition is now at $w_{\rm L}=1$ with a nonzero slope. Substitution in Eq.~\eqref{eq:square} gives
\begin{align}
 f_{\rm L}(w_{\rm L})&=\psi-2K=\log(1+y)\nonumber\\
 &\quad-\sum_{j\ge1}\frac{\binom{2j}{j}^2}{4j}
       \left[\frac{y(1-y)^2}{(1+y)^4}\right]^j .
 \label{eq:low2d}
\end{align}
We match the series in $w_{\rm L}$ with $p$ terms $(1-w_{\rm L})^j\log(1-w_{\rm L})$, $2\le j\le p+1$, and a polynomial of degree $n-p$. The leading singularity is now $(1-w_{\rm L})^2\log(1-w_{\rm L})$ because $1-w_{\rm L}$ vanishes linearly in $K-K_{\mathrm{c}}$. For the approximant $\widehat f_{\rm L}$ we have $\widehat{E}_c=2-4\widehat f_{\rm L}'(1)$. The node at 1 in Eq.~\eqref{eq:laplace} is simple. Its residue gives the change from $n-1$ to $n$ for $n>2p+1$,
\begin{equation}
 \delta\widehat{E}_c=-4(n-p)\binom np\varepsilon^{(w_{\rm L})}_{n,p},
 \label{eq:direct}
\end{equation}
where the superscript specifies the series variable.

\begin{figure}[tb]
\centering
\includegraphics[width=\columnwidth]{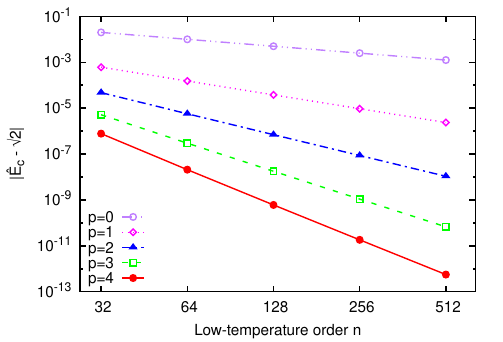}

\caption{Error $|\widehat{E}_c-\sqrt2|$ in the square-lattice critical energy obtained from Eq.~\eqref{eq:low2d}, plotted against the low-temperature order $n$ on logarithmic scales. Symbols mark $n=32$, $64$, $128$, $256$, and $512$. Violet open circles (dash-double-dotted line) show the polynomial truncation ($p=0$). Magenta open diamonds (dotted), blue filled triangles (dash-dotted), green open squares (dashed), and red filled circles (solid) denote $p=1,2,3,4$ terms of the form $(1-w_{\rm L})^j\log(1-w_{\rm L})$, respectively.}
\label{fig:low2d}
\end{figure}

At $n=512$ adding $(1-w_{\rm L})^5\log(1-w_{\rm L})$ makes the critical energy 127 times as sensitive to the last coefficient [Eq.~\eqref{eq:direct}]. The prediction error decreases by a factor of about $12\,180$. The last energy change therefore decreases by a factor of 96, close to the factor of 120 found for the actual error. Over the full range from $p=0$ to $p=4$, the absolute energy error falls from $1.24\times10^{-3}$ to $5.61\times10^{-13}$ (Fig.~\ref{fig:low2d}). We checked the results by interval arithmetic at 86 and 120 decimal places.

\section{The simple-cubic Ising model}\label{sec:cubic}

\subsection{Series variables and matching at the transition}\label{sec:matching}
For the simple-cubic lattice the ground-state energy is $-3J$ per spin. We now denote the orders in the high- and low-temperature variables by $N$ and $n$, respectively. We approximate the high-temperature pressure through order $N$ in $z=(K/K_{\mathrm c})^2$ and the low-temperature pressure minus $3K$ through order $n$ in $w$, where
\begin{align}
 y&=e^{-4K},\quad y_c=e^{-4K_{\mathrm{c}}},\quad
 \xi=\frac{y_c}{1+\eta y_c},\nonumber\\
 w&=\frac{y}{\xi(1+\eta y)},\qquad
 \gamma=\frac{4K_{\mathrm{c}}}{1+\eta y_c}.
 \label{eq:map}
\end{align}

The parameter $\eta$ controls the change of variable. The identity $\eta\xi w=1-1/(1+\eta y)$ exhibits the Euler transformation~\cite{ezawa13,dlmf}, with $w$ normalized to unity at the transition. We use the high-temperature series of Arisue and Fujiwara~\cite{r5} through $K^{46}$ and the low-temperature series tabulated by Andr\'en~\cite{andren} through $y^{32}$. If $b_j$ is the coefficient of $y^j$ in $\psi-3K$, expanding $y=\xi w/(1-\eta\xi w)$ gives
\begin{equation}
 q_k=\xi^k\sum_{j=1}^k\binom{k-1}{j-1}\eta^{k-j}b_j,\quad k\ge1 .
 \label{eq:transform}
\end{equation}
Here $q_0=0$. With the critical coupling, specific-heat exponent, and leading correction exponent fixed at $K_{\mathrm{c}}=0.221654626$, $\alpha=0.11008708$, and $\Delta=0.5241$~\cite{r6,chang,r7}, we use
\begin{equation}
 \lambda_j=2-\alpha+s_j,\qquad
 (s_0,\ldots,s_4)=(0,\Delta,1,1+\Delta,2).
 \label{eq:exponents}
\end{equation}
We used the correlation-length exponent $\nu=1/(3-1.41262528)$ and the irrelevant exponent $\omega=0.832$ to calculate $\alpha=2-3\nu$ and $\Delta=\nu\omega$, rounding as shown. We retain the first $p$ entries in Eq.~\eqref{eq:exponents} and examine the effect of substituting other correction exponents below.

\begin{table}[tb]
\caption{Critical quantities for the simple-cubic lattice. We evaluate Eqs.~(A24), (A25), and (A28) of Hasenbusch~\cite{h12bulk} at the nominal inputs $(0.22165462,0.63002,0.832)$ for $(K_{\rm c},\nu,\omega)$ and then at the inputs of Sec.~\ref{sec:matching}. Parentheses in the column for nominal parameters indicate the spread among selected differential approximants.}
\label{tab:critical}
\begin{ruledtabular}
\begin{tabular}{lrrr}
 & This work & \multicolumn{2}{c}{Hasenbusch~\cite{h12bulk}}\\
Quantity & $(N=23)$ & Nominal & At our inputs\\\hline
$\psi_c$ & 0.7778500436 & 0.7778500417(4) & 0.7778500476\\
$E_c$ & 0.99059597 & 0.9906058(8) & 0.99060633\\
$B/K_{\rm c}^2$ & $-28.560$ & $-29.07(3)$ & $-28.975$\\
\end{tabular}
\end{ruledtabular}
\end{table}

At high temperature we use all five powers with $r_0=0$ in $z$. Put $\theta=|K/K_{\rm c}-1|$ and $B_\pm=\lim_{\theta\to0}(C_\pm-A_\pm\theta^{-\alpha})$, where $A_\pm$ are the leading amplitudes. As in Sec.~8.3 of LLQS~\cite{r19}, we match $\psi$ and $E$ and assume $B_-=B_+=B$. The high-temperature branch fixes these three values. With primes denoting $K$ derivatives at the transition, the regular coefficients for $\psi-3K$ are
\begin{align}
 d_0&=\psi_c-3K_{\mathrm{c}},\qquad
 d_1=-(E_c-3)/w'_c,\nonumber\\
 d_2&=\frac{B/K_{\mathrm{c}}^2+d_1w''_c}{2(w'_c)^2}.
 \label{eq:jet}
\end{align}
Appendix~\ref{app:formula} gives the explicit pressure on both sides. In the convention of Hasenbusch~\cite{h12bulk}, $\psi_c=-f_{\rm ns}$ and the regular part of $\partial_K E$ is $B/K_{\rm c}^2$ (Table~\ref{tab:critical}). At common inputs our $E_c$ lies $10.36\times10^{-6}$ below the reference estimate. This offset enters every energy through
\begin{equation}
 E(K)=E_c+\int_{K_{\rm c}}^K \frac{C(K')}{K'^2}\,\mathrm dK' .
 \label{eq:criticaloffset}
\end{equation}

\begin{table}[tb]
\caption{Adding the coefficient of $w^{32}$ at $N=23$ and $\eta=1$. The energy change $\delta E$ and residual $e_{E}$ are measured from the order-31 estimate and the Monte Carlo value, respectively. Root-mean-square (RMS) values use five couplings for $E$ and 50 for $C$.}
\label{tab:effects}
\begin{ruledtabular}
\begin{tabular}{lrr}
Quantity & $p=4$ & $p=5$\\\hline
$10^8\varepsilon_{32,p}$&$-2.0377$&$-1.0476$\\
$W_{32,p}$&24\,312&353\,863\\
$\mathrm{RMS}(\partial_K\Phi_{32,p})$&120.73&1347.44\\
$10^6\mathrm{RMS}(\delta E)$&2.46&14.12\\
$10^6\mathrm{RMS}(e_{E})$&4.87&29.39\\
RMS relative residual in $C$ (\%)&0.165825&0.165797\\
$A_+/A_-$&0.534213&0.535231\\
\end{tabular}
\end{ruledtabular}
\end{table}

\subsection{One additional coefficient at order 32}
We give equal weight to the five energies of Hasenbusch~\cite{h12bulk} at $K=0.2219$ to $0.2223$ in steps of $0.0001$, and separately to the 50 specific heats of Feng and Bl\"ote~\cite{r12}. The residuals are $E-E_{\rm MC}$ and $C/C_{\rm MC}-1$.

At $K=0.2221$ the derivatives $\partial_K\Phi_{32,p}$ are $123.08$ and $1380.49$ for $p=4$ and 5. Multiplying by the respective prediction errors in Table~\ref{tab:effects} gives energy changes of $-2.51$ and $-14.46$ in units of $10^{-6}$ (Fig.~\ref{fig:opening}). Over the five couplings the root-mean-square (RMS) sensitivity increases by a factor of $11.16$. The ratio of RMS changes is therefore $11.16(1.0476/2.0377)=5.74$. Both order-32 estimates lie below all five Monte Carlo values, with RMS residuals of $4.87$ and $29.39$ in units of $10^{-6}$. The statistical uncertainties of the five measurements range from $1.0$ to $1.7$ on this scale.

Since $\lambda_4=\lambda_0+2$, Eq.~\eqref{eq:extrap} adds $13.555$ times the last $p=4$ increment to the ordered amplitude, taking it from $2.46371$ to $2.45902$. Both amplitude ratios lie within the interval $0.5362(20)$ of Ref.~\cite{h12bulk}.

The five couplings sample a narrow part of the curves in Fig.~\ref{fig:response}. At $n=32$ and $\eta=1$ they give $0.0222\leq x=nt\leq0.0585$. As $t\to0$ the leading term $W_{32,p}t^{\lambda_0}$ gives a ratio $W_{32,5}/W_{32,4}=14.56$ for the two energy sensitivities. At the five couplings the RMS of $\partial_K\Phi_{32,p}$ is only $34.1\%$ of the RMS obtained from this term alone for $p=4$ and $26.2\%$ for $p=5$. The other terms therefore reduce the ratio to $11.16$. The comparison probes the matching conditions and the singular amplitudes close to the transition, where the energy varies rapidly.

\subsection{Comparison with Li, Li, Qi, and Sun}\label{sec:equal}
Following Sec.~8.3 and Appendix~D of LLQS~\cite{r19}, we use the series through $K^{34}$ and $y^{32}$ with $K_{\rm c}=1/4.51151873$, $\alpha=0.11015$, and $\Delta=0.52$. We set $\eta=1$ for the pressure. Our reconstruction of their Pad\'e continuation (Appendix~\ref{app:llqs}) reproduces the reported maximum relative specific-heat residual of $0.6735\%$ and 45 of 50 estimates within the quoted uncertainties. Each pressure approximant gives 44.

We also include the five disordered energies at $K=0.2206$, $0.2207$, $0.2208$, $0.2210$, and $0.2213$~\cite{h12bulk}. We computed all Pad\'e energy residuals in Table~\ref{tab:llqs} from this reconstruction. In units of $10^{-6}$ the RMS residual in the ordered phase falls from $246.47$ to $20.92$ on changing the low-temperature degrees from $[14/15]$ to $[16/13]$. For 80 choices of degrees and matching exponents it ranges from $3.23$ to $1090$ with median $235$. Five choices give a smaller residual than the $9.56$ obtained with four singular terms.

\begin{table}[tb]
\caption{Simple-cubic model with the series orders and critical parameters of LLQS. The first two numerical columns give the RMS and largest absolute relative residuals in the specific heat in percent. The last two give RMS energy residuals in units of $10^{-6}$ at five couplings in each phase. All Pad\'e rows use $[7/8]$ at high temperature and the same matching exponents. The first row uses the degrees of LLQS.}
\label{tab:llqs}
\begin{ruledtabular}
\begin{tabular}{lrrrr}
Approximant & RMS $C$ & Max.\ $C$ & $E_+$ & $E_-$\\\hline
$[14/15]$ & 0.16892 & 0.6735 & 3.995 & 246.47\\
$[13/16]$ & 0.16862 & 0.6735 & 3.995 & 234.15\\
$[15/14]$ & 0.16698 & 0.6735 & 3.995 & 149.42\\
$[16/13]$ & 0.16586 & 0.6735 & 3.995 & 20.92\\
$p=4$ & 0.16583 & 0.6725 & 3.969 & 9.56\\
$p=5$ & 0.16580 & 0.6725 & 3.969 & 34.03\\
\end{tabular}
\end{ruledtabular}
\end{table}

\begin{figure}[tb]
\includegraphics[width=\columnwidth]{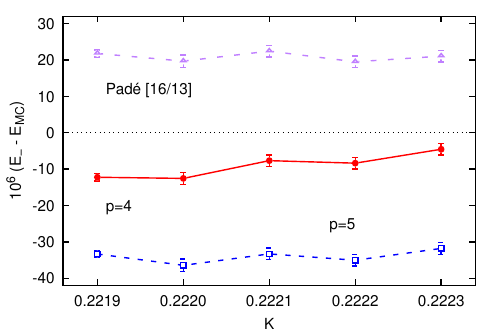}
\caption{Energy residuals $E_--E_{\rm MC}$ in the ordered phase for the continuations in Table~\ref{tab:llqs}, in units of $10^{-6}$. Red filled circles (solid line) and blue open squares (dashed line) denote the pressure approximants with $p=4$ and $p=5$ singular terms, respectively. Violet open triangles (widely spaced dashes) denote the $[16/13]$ Pad\'e approximant. Vertical bars on the symbols give the Monte Carlo uncertainties~\cite{h12bulk}. The dotted line marks zero. The $[14/15]$ residuals range from $188$ to $289$ in the plotted units and lie above the frame.}
\label{fig:resid}
\end{figure}

The $[16/13]$ residuals in Fig.~\ref{fig:resid} have a mean of $20.89\times10^{-6}$, close to their RMS value. The $[14/15]$ mean is $243.88\times10^{-6}$. Even at the closest coupling, $K=0.2219$, the entire integral in Eq.~\eqref{eq:criticaloffset} lies in the gap between specific-heat measurements.

\begin{figure}[t]
\centering
\includegraphics[width=\columnwidth]{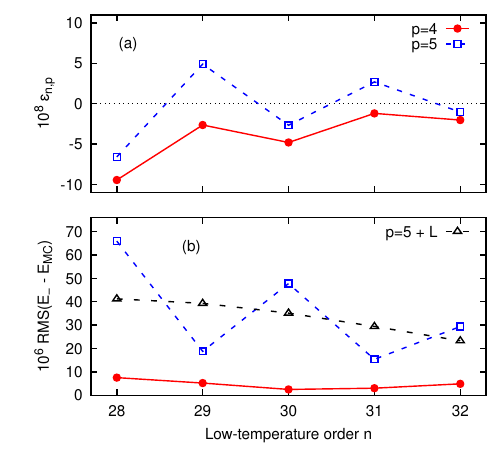}

\caption{Simple-cubic Ising model at $N=23$ and $\eta=1$ as a function of the low-temperature order $n$. (a) Signed prediction error $\varepsilon_{n,p}$ for the coefficient of $w^n$, multiplied by $10^8$. (b) RMS energy residual at five couplings in the ordered phase~\cite{h12bulk}, in units of $10^{-6}$. In both panels red filled circles (solid line) and blue open squares (dashed line) denote $p=4$ and $p=5$ singular terms, respectively. Black open triangles joined by a dashed line in (b) show the approximant for $p=5$ with the additional term $L$ of Eq.~\eqref{eq:negative}. The dotted line in (a) marks zero.}
\label{fig:orders}
\end{figure}

\begin{table}[tb]
\caption{Results for 35 pairs of orders $(N,n)$ at each value of $\eta$. Columns 2 and 3 count the cases with smaller $|\varepsilon_{n,p}|$ for $p=5$ and smaller ordered RMS energy residual for $p=4$, respectively. The last two columns give the RMS over all $35\times5$ residuals in units of $10^{-6}$.}
\label{tab:grid}
\begin{ruledtabular}
\begin{tabular}{ccccc}
$\eta$ & $|\varepsilon_5|<|\varepsilon_4|$ & $\mathrm{RMS}_4<\mathrm{RMS}_5$ & $p=4$ & $p=5$\\\hline
1 & 21 & 35 & 5.06 & 40.88\\
1.5 & 35 & 28 & 31.15 & 43.04\\
\end{tabular}
\end{ruledtabular}
\end{table}

\subsection{Dependence on series order and choice of variable}
With the critical parameters of Sec.~\ref{sec:matching}, we varied $N=17,\ldots,23$ and $n=28,\ldots,32$ independently for $\eta=1$ and $1.5$ (Table~\ref{tab:grid}). In 63 of 70 comparisons the smaller energy residual occurs at $p=4$. Choosing $p$ by the smaller prediction error would select the more accurate energy 21 times, and choosing by the smaller RMS change would do so 42 times. The RMS relative residual in $C$ is slightly smaller for $p=5$ in all 70 cases.

The even--odd variation at $\eta=1$ in Fig.~\ref{fig:orders} follows in part from the subtraction in Eq.~\eqref{eq:difference}. At $N=23$ the two contributions to $10^8\varepsilon_{32,5}$ are $-2.0377$ and $(30-\lambda_4)1.2135/32\simeq0.9901$. At order 31 the second term dominates and the sign reverses. Including a logarithmic term at the negative-axis singularity estimated by Guttmann and Enting~\cite{ge} reduces this variation. Appendix~\ref{app:cert} gives the calculation and the positivity test for $C$.

\subsection{Mean and centered parts of the energy residual}\label{sec:compare}

The matching data give a separate contribution to the spread. At $n=32$ and $\eta=1$ the derivatives of $A_{n,4}$ with respect to $(\psi_c,E_c,B)$ at fixed series coefficients are $(-6315,-38.98,-0.377)$, to the precision shown. For $A_{n,5}$ they are $(-11533,-54.65,-0.357)$. These numbers follow by substituting Eq.~\eqref{eq:jet} into the derivative $-L_{\lambda_0}(i)$ of Sec.~\ref{sec:update} and multiplying by the factor in Eq.~\eqref{eq:amp}. For example, an isolated shift of $10^{-7}$ in $\psi_c$ would shift $A_{n,5}$ by $-0.00115$. For a change in $N$ all three shifts enter together.

Subtracting the mean over the five couplings isolates the temperature dependence of the residual (Table~\ref{tab:parts}). In units of $10^{-6}$ the centered RMS falls from $2.00$ to $1.71$ on adding the fifth term. The mean moves from $-4.44$ to $-29.34$. In Eq.~\eqref{eq:criticaloffset} the common offset of $-10.36$ combines with contributions of $+5.92$ and $-18.98$ from the integral. Replacing $E_c$ alone or all three matching data leaves $p=4$ with the smaller full RMS residual.

\begin{table}[tb]
\caption{Energy residuals $E-E_{\rm MC}$ in units of $10^{-6}$ at the five couplings in Fig.~\ref{fig:opening}. The first two rows use the matching data from the high-temperature series at $N=23$. We then replace $E_c$ alone or all three matching data by the values in the last column of Table~\ref{tab:critical}, multiplying the last entry by $K_{\rm c}^2$ to recover $B$. We use unrounded values throughout. The low-temperature order $n=32$ and $\eta=1$ are fixed.}
\label{tab:parts}
\begin{ruledtabular}
\begin{tabular}{lcrrr}
Replacement & $p$ & Mean & Centered RMS & RMS\\\hline
None & 4 & $-4.4363$ & 2.0005 & 4.8665\\
     & 5 & $-29.3353$ & 1.7092 & 29.3851\\
$E_c$ only & 4 & $+1.6171$ & 1.4639 & 2.1813\\
     & 5 & $-24.1436$ & 2.2467 & 24.2480\\
All three & 4 & $+7.3525$ & 1.4205 & 7.4885\\
     & 5 & $-20.6200$ & 2.3515 & 20.7537\\
\end{tabular}
\end{ruledtabular}
\end{table}

\section{An application to the kinetic energy gradient expansion}\label{sec:dft}
In density functional theory we encounter a related problem when adding the fourth-order gradient correction to the kinetic energy of noninteracting electrons~\cite{hodges73,bb97,pc,laricchia}. Here the expansion supplies no critical exponent. We use a simple choice to examine the effect on the kinetic potential.

For an unpolarized density $\rho$ in atomic units, put $k_F=(3\pi^2\rho)^{1/3}$, $X=|\nabla\rho|^2/(4k_F^2\rho^2)$, and $q=\nabla^2\rho/(4k_F^2\rho)$. Write the kinetic energy as
\begin{equation}
 T[F]=\tfrac3{10}\int k_F^2\rho F\,\mathrm d^3r,\qquad F=\tfrac53 X+P.
\end{equation}
The Pauli enhancement factor $P$ through second order (GE2) is $1-a_{\rm P}X$, with $a_{\rm P}=40/27$. The next term is $Q_4=8q^2/81-Xq/9+8X^2/243$.

On a ray $q=\kappa X$, set $t=X_0/(X_0+X)$, $w=1-t$, $\ell=1-\sqrt t$ and $\zeta=a_{\rm P}X_0>0$. To impose decay of $P$ at large $X$, we approximate $P/t$ with $r_0=0$ and one exponent $1/2$. The order-one fit $1+2(1-\zeta)\ell$ predicts $(1-\zeta)/4$ for the coefficient of $w^2$. Using $\Phi_{2,1}=4\ell^2$ in Eq.~\eqref{eq:update} and restoring $q$ gives
\begin{align}
 P^{(2)}&=t[1+2(1-\zeta)\ell],\nonumber\\
 P^{(4)}-P^{(2)}&=\frac{4t^3}{(1+\sqrt t)^2}
 \left[Q_4-\frac{7\zeta-3}{4X_0^2}X^2\right].
\end{align}

We evaluated $T$ and $v=\delta T/\delta\rho$ on the exact densities of filled oscillator shells through $M=0,\ldots,8$ in the potential $r^2/2$~\cite{brack}. With $Z$ an auxiliary variable, the occupied shells give the density

\begin{equation}
 \rho_M(r)=\frac{2}{\pi^{3/2}}[Z^M]\,
 \frac{\exp[-r^2(1-Z)/(1+Z)]}{(1-Z)(1-Z^2)^{3/2}} .
 \label{eq:mehler}
\end{equation}
\begin{table}[tb]
\caption{Signed kinetic energy error in percent and potential error in oscillator units for 70 electrons ($M=4$). Here $T_{\rm ex}$ is half the sum of occupied oscillator energies.}
\label{tab:trap}
\begin{ruledtabular}
\begin{tabular}{lcrr}
Approximation & $\zeta$ & $100(T/T_{\rm ex}-1)$ & $D_v$\\\hline
GE2 & & $+0.2928$ & 0.14660\\
$P^{(2)}$ & $2/3$ & $+6.3670$ & 0.29639\\
$P^{(4)}$ & $2/3$ & $+5.6596$ & 0.30590\\
$P^{(2)}$ & $3/7$ & $+5.9385$ & 0.30663\\
$P^{(4)}$ & $3/7$ & $+5.9616$ & 0.30912\\
\end{tabular}
\end{ruledtabular}
\end{table}

Writing subscripts on $F$ for partial derivatives, integration by parts gives

\begin{align}
 v[F]=\frac{\delta T[F]}{\delta\rho}
 &=\frac{k_F^2}{10}(5F-8XF_X-5q F_q)\nonumber\\
 &\quad-\frac3{20}\nabla\cdot(F_X\nabla\log\rho)
       +\frac3{40}\nabla^2 F_q .
 \label{eq:pot}
\end{align}
We used 960 Gauss--Legendre points up to $r=\sqrt{2M+3}+8$ in oscillator units. Since the exact kinetic potential equals $-r^2/2$ up to a constant, we measure the error $D_v$ by the standard deviation of $v+r^2/2$ with weight $\rho/\int\rho\,\mathrm d^3r$.

For $\zeta=2/3$ the fourth-order correction removes a contribution of $0.7350\%$ of $T_{\rm ex}$ and adds $0.0276\%$ for 70 electrons. The energy moves closer to the exact value as $D_v$ increases (Table~\ref{tab:trap}). At $\zeta=3/7$ the subtracted term vanishes, so the correction is nonnegative for every density. GE2 gives the smallest energy and potential errors of these five approximations on all nine densities.

\section{Conclusions}
A single coefficient changes the energy by the product of its prediction error and the derivative of a known sensitivity function. On the square lattice the positive moment representation also lets us bound the remaining error from the last increment. For the simple-cubic series, the fifth singular power acts as an extrapolation of the ordered amplitude. Its sensitivity to alternating errors helps explain the order dependence near the transition. 

The five energies in the gap between specific-heat measurements provide a check on the matching of the two phases. With the inputs of LLQS~\cite{r19}, the RMS relative specific-heat residuals are $0.166\%$ for four powers and $0.169\%$ for our reconstruction of their Pad\'e continuation. The ordered energy residual in the latter calculation depends strongly on the Pad\'e degrees. For these series, examining the increment, the critical energy, and the variation of the residual with temperature separately helps identify the source of the discrepancy.

\begin{acknowledgments}
The author used OpenAI ChatGPT with Codex and Anthropic Claude to develop and check derivations, write and run numerical programs, analyze the results, and polish the English.
\end{acknowledgments}
\section*{Data availability}
The data and computational codes supporting the findings of this study are available from the author upon reasonable request.

\appendix
\raggedbottom
\section{Closed forms for the simple-cubic Ising pressure}\label{app:formula}
The two approximants in Fig.~\ref{fig:opening} at order 32 share a high-temperature branch. For $N=23$, $n=32$, $\eta=1$, $K_{\mathrm{c}}=0.221654626$, $\alpha=0.11008708$, and $\Delta=0.5241$, the reduced pressure per spin for $p=4,5$ is
\begin{equation}
 \widehat\psi_p(K)=
 \begin{cases}
 F_+(z), &0\le K<K_{\mathrm{c}},\\
 \psi_{\rm c},& K=K_{\mathrm{c}},\\
 3K+F_{-,p}(w), &K>K_{\mathrm{c}} ,
 \end{cases}
 \label{eq:refbranches}
\end{equation}
where $\psi_{\rm c}\simeq0.777850043601228$ and
\begin{align}
 z&=(K/0.221654626)^2,\nonumber\\
 w&=\frac{1+e^{4K_{\mathrm{c}}}}{1+e^{4K}}
   =\frac{e^{-4K}}{\xi(1+e^{-4K})},\qquad
 \xi=\frac{1}{1+e^{4K_{\mathrm{c}}}}.
 \label{eq:refw}
\end{align}
We evaluate $\xi\simeq0.291808142100623$ from Eq.~\eqref{eq:refw} to keep $w(K_{\mathrm{c}})=1$. The coefficients below are rounded to 15 significant digits after matching, sign tests, and numerical comparisons. Table~\ref{tab:coeff} gives the resulting specific-heat amplitudes and energy residuals.

\begin{table}[tb]
\caption{Low-temperature amplitudes and RMS residuals of the unrounded expressions in Appendix~\ref{app:formula}. The last column gives the RMS of $E_- -E_{\rm MC}$ at the five couplings of Fig.~\ref{fig:opening} in units of $10^{-6}$. The corresponding high-temperature RMS is $4.12$ for both approximants at the five disordered couplings of Ref.~\cite{h12bulk}.}
\label{tab:coeff}
\begin{ruledtabular}
\begin{tabular}{crrr}
$p$ & $A_-$ & $A_+/A_-$ & RMS\\\hline
4 & 2.46370774469730 & 0.534213282061080 & 4.87\\
5 & 2.45902095195133 & 0.535231470593870 & 29.39\\
\end{tabular}
\end{ruledtabular}
\end{table}

\subsection{Common high-temperature branch}
The five singular terms match $z^{19}$ through $z^{23}$. The degree-18 polynomial restores the preceding terms, starting with $F_+(z)=\log 2+\tfrac32K_{\mathrm{c}}^2z+\tfrac{11}4K_{\mathrm{c}}^4z^2+\mathrm{O}(z^3)$.
\begin{equation}
\begin{aligned}
 F_{+}(z)&\simeq 0.181025659019673\\
 &{}+1.33508750584708\,z\\
 &{}-0.956668195573649\,z^{2}\\
 &{}+0.185733013184650\,z^{3}\\
 &{}+0.0325329979907429\,z^{4}\\
 &{}+0.000131980718419680\,z^{5}\\
 &{}+6.53976467839832\times10^{-6}\,z^{6}\\
 &{}+5.18289034524003\times10^{-7}\,z^{7}\\
 &{}+3.48397180203922\times10^{-8}\,z^{8}\\
 &{}-3.95887384595625\times10^{-9}\,z^{9}\\
 &{}-3.75564981451079\times10^{-9}\,z^{10}\\
 &{}-1.74790951333032\times10^{-9}\,z^{11}\\
 &{}-6.75843512350325\times10^{-10}\,z^{12}\\
 &{}-2.36710746353261\times10^{-10}\,z^{13}\\
 &{}-7.58432579520411\times10^{-11}\,z^{14}\\
 &{}-2.17837065142711\times10^{-11}\,z^{15}\\
 &{}-5.36003758145474\times10^{-12}\,z^{16}\\
 &{}-1.02477377134760\times10^{-12}\,z^{17}\\
 &{}-1.16672081685484\times10^{-13}\,z^{18}\\[2pt]
 &{}+0.211151458793891\,(1-z)^{1.88991292}\\
 &{}-0.0149449380529127\,(1-z)^{2.41401292}\\
 &{}+0.294606372299440\,(1-z)^{2.88991292}\\
 &{}+0.0753618857498624\,(1-z)^{3.41401292}\\
 &{}-0.0540532572500086\,(1-z)^{3.88991292}.
\end{aligned}
\label{eq:refhigh}
\end{equation}

\subsection{Ordered branch with five singular terms}
After subtraction of $3K$, the five singular terms match the coefficients of $w^{31}$ and $w^{32}$ and the three conditions in Eq.~\eqref{eq:jet}. The polynomial ends at degree 30.
\begin{equation}
\begin{aligned}
 F_{-,5}(w)&\simeq -41.6082341704294\\
 &{}+173.409856763527\,w\\
 &{}-272.373659534313\,w^{2}\\
 &{}+189.419972232735\,w^{3}\\
 &{}-47.7201724929328\,w^{4}\\
 &{}-0.832066111332758\,w^{5}\\
 &{}-0.132891900596516\,w^{6}\\
 &{}-0.0335677208307794\,w^{7}\\
 &{}-0.0106395458595383\,w^{8}\\
 &{}-0.00360056054935782\,w^{9}\\
 &{}-0.00136024275114017\,w^{10}\\
 &{}-0.000471473162142171\,w^{11}\\
 &{}-0.000192047781735036\,w^{12}\\
 &{}-5.68524501082200\times10^{-5}\,w^{13}\\
 &{}-2.65762299503778\times10^{-5}\,w^{14}\\
 &{}-3.71479470733835\times10^{-6}\,w^{15}\\
 &{}-3.57720125189079\times10^{-6}\,w^{16}\\
 &{}+1.25561600354611\times10^{-6}\,w^{17}\\
 &{}-3.80453033037733\times10^{-7}\,w^{18}\\
 &{}+1.08238376753338\times10^{-6}\,w^{19}\\
 &{}+1.52773967630217\times10^{-7}\,w^{20}\\
 &{}+6.83441930022535\times10^{-7}\,w^{21}\\
 &{}+2.00015102254927\times10^{-7}\,w^{22}\\
 &{}+3.77212686588612\times10^{-7}\,w^{23}\\
 &{}+1.15164425237501\times10^{-7}\,w^{24}\\
 &{}+1.64211044476276\times10^{-7}\,w^{25}\\
 &{}+2.78308000215847\times10^{-8}\,w^{26}\\
 &{}+4.46301631635316\times10^{-8}\,w^{27}\\
 &{}-1.53323874397419\times10^{-8}\,w^{28}\\
 &{}+4.07352873151710\times10^{-10}\,w^{29}\\
 &{}-1.73471390873045\times10^{-8}\,w^{30}\\[2pt]
 &{}+3.52328302862746\,(1-w)^{1.88991292}\\
 &{}-0.455990708082939\,(1-w)^{2.41401292}\\
 &{}-11.2879633464632\,(1-w)^{2.88991292}\\
 &{}-13.9589306793863\,(1-w)^{3.41401292}\\
 &{}+63.7878358757344\,(1-w)^{3.88991292}.
\end{aligned}
\label{eq:reflow}
\end{equation}

\subsection{Ordered branch with four singular terms}
The four singular terms satisfy the same three conditions at the transition and match the coefficient of $w^{32}$. The polynomial now retains the term of degree 31.
\begin{equation}
\begin{aligned}
 F_{-,4}(w)&\simeq -7.32675457746763\\
 &{}+20.3199113571098\,w\\
 &{}-20.2600840010510\,w^{2}\\
 &{}+8.44125829858785\,w^{3}\\
 &{}-0.924850272268922\,w^{4}\\
 &{}-0.105957577114867\,w^{5}\\
 &{}-0.0243043586924421\,w^{6}\\
 &{}-0.00607495511585406\,w^{7}\\
 &{}-0.00149485461140135\,w^{8}\\
 &{}+1.07233564265412\times10^{-5}\,w^{9}\\
 &{}+0.000246006703830468\,w^{10}\\
 &{}+0.000308256710679704\,w^{11}\\
 &{}+0.000212644338941877\,w^{12}\\
 &{}+0.000164532181515340\,w^{13}\\
 &{}+9.97474696846795\times10^{-5}\,w^{14}\\
 &{}+7.08786951498798\times10^{-5}\,w^{15}\\
 &{}+4.17225445223531\times10^{-5}\,w^{16}\\
 &{}+2.94055359795049\times10^{-5}\,w^{17}\\
 &{}+1.74435760570845\times10^{-5}\,w^{18}\\
 &{}+1.25397273353870\times10^{-5}\,w^{19}\\
 &{}+7.60468660692456\times10^{-6}\,w^{20}\\
 &{}+5.57214392424825\times10^{-6}\,w^{21}\\
 &{}+3.42482810980508\times10^{-6}\,w^{22}\\
 &{}+2.50912012282238\times10^{-6}\,w^{23}\\
 &{}+1.52240734987105\times10^{-6}\,w^{24}\\
 &{}+1.08751723541304\times10^{-6}\,w^{25}\\
 &{}+6.26410549508751\times10^{-7}\,w^{26}\\
 &{}+4.24821362879337\times10^{-7}\,w^{27}\\
 &{}+2.18073025681701\times10^{-7}\,w^{28}\\
 &{}+1.35551048059536\times10^{-7}\,w^{29}\\
 &{}+5.25727669823014\times10^{-8}\,w^{30}\\
 &{}+2.72535007138127\times10^{-8}\,w^{31}\\[2pt]
 &{}+3.52999826109731\,(1-w)^{1.88991292}\\
 &{}-0.731201739467702\,(1-w)^{2.41401292}\\
 &{}+0.0855844719770478\,(1-w)^{2.88991292}\\
 &{}+4.44237358386098\,(1-w)^{3.41401292}.
\end{aligned}
\label{eq:reflowfour}
\end{equation}

\subsection{Energy, specific heat, and critical limits}
For either branch let $x$ denote its argument and write $F(x)$ for the corresponding function above. Let $\pi_k$ multiply $x^k$ in the polynomial of degree $m$ and $c_j$ multiply $(1-x)^{\lambda_j}$ in the order shown. Then
\begin{align}
 F'(x)&=\sum_{k=1}^m k\pi_k x^{k-1}
 -\sum_j c_j\lambda_j(1-x)^{\lambda_j-1},\nonumber\\
 F''(x)&=\sum_{k=2}^m k(k-1)\pi_k x^{k-2}\nonumber\\
 &\quad+\sum_j c_j\lambda_j(\lambda_j-1)(1-x)^{\lambda_j-2}.
 \label{eq:refderivs}
\end{align}
Writing $h=1-\xi w$ and $F_-=F_{-,p}$, the chain rule gives
\begin{align}
 E_+&=2K F_+'(z)/K_{\mathrm{c}}^2,\nonumber\\
 C_+&=2zF_+'(z)+4z^2F_+''(z),\nonumber\\
 E_-&=3-4wh F_-'(w),\nonumber\\
 C_-&=16K^2wh\big[wh F_-''(w)+(2h-1)F_-'(w)\big].
 \label{eq:refobs}
\end{align}
The physical energy per spin is $-J E$ and the entropy in units of $k_{\mathrm{B}}$ is $s_{\rm th}=\widehat\psi_p-K E$.

At $K=0.2221$, Eqs.~\eqref{eq:refbranches} and \eqref{eq:refobs} give
\begin{equation*}
 \begin{aligned}
 \widehat\psi_5&\simeq0.778300020383,&
 \widehat\psi_4&\simeq0.778300028516,\\
 E_{-,5}&\simeq1.02709711707,&
 E_{-,4}&\simeq1.02712273930,\\
 C_{-,5}&\simeq3.41319118,&
 C_{-,4}&\simeq3.41385932 .
 \end{aligned}
\end{equation*}

At $K_{\mathrm{c}}$ all noninteger powers and their first derivatives vanish. Both approximants have the same critical energy, entropy, regular constant of the specific heat, and high-temperature amplitude
\begin{align}
 E_{\rm c}&\simeq0.990595973785655,\nonumber\\
 s_{{\rm th},c}&\simeq0.558279863514663,\nonumber\\
 B&\simeq-1.40316490436401,\nonumber\\
 A_+&\simeq1.31614540033405 .
 \label{eq:reflimits}
\end{align}
Here $A_+$ is obtained from the leading noninteger power on the high-temperature side. With $\theta=|K/K_{\mathrm{c}}-1|$ the specific heat behaves as $C_\pm=A_\pm\theta^{-\alpha}+B+\mathrm{O}(\theta^{\Delta-\alpha})$. At $K=0.2221$ the two pressures differ by only $8.13\times10^{-9}$ and their first derivatives by $2.56\times10^{-5}$.

\subsection{Stable evaluation at low temperature}
The constant, linear, and quadratic terms of each ordered branch cancel at $w=0$, giving $F_{-,p}(w)=\xi^3w^3+\mathrm{O}(w^4)$. Rounding the coefficients before summation spoils this cancellation. For $w\le1/4$ we instead use the original $q_k$ of Eq.~\eqref{eq:transform} and the unrounded $c_j$ in the equivalent expression
\begin{align}
 F_{-,p}(w)&=\sum_{k=3}^{32}q_k w^k+
       \sum_{j=0}^{p-1}c_jT_{32}(w,\lambda_j),\nonumber\\
 T_n(w,\lambda)&=(1-w)^\lambda-\sum_{k=0}^n g_k(\lambda)w^k .
 \label{eq:explicit}
\end{align}
To avoid subtracting nearly equal numbers in $T_n$ we sum its tail using the Gauss hypergeometric function. For $i=0,1,2$ the binomial recurrence gives
\begin{align}
 \partial_w^i T_n(w,\lambda)
 &=g_{n+1}(\lambda)\frac{(n+1)!\,w^{n+1-i}}{(n+1-i)!}
 \nonumber\\
 &\quad\times {}_2F_1(1,n+1-\lambda;n+2-i;w).
 \label{eq:cold}
\end{align}
In particular, factoring $w^3$ out of the ordered correction $f=\widehat\psi_--3K$ avoids cancellation between the ground-state terms. The energy deficit is $3-E=4wh\,\partial_w f$, and the entropy is $f+K(3-E)$.

\section{Additional tests for the simple-cubic lattice}\label{app:cert}
\subsection{An additional singularity on the negative axis}
Guttmann and Enting~\cite{ge} estimated a nonphysical singularity at $y=-y_0$ with $y_0=0.2853(3)$, closer to the origin than the physical transition. Their estimate of a specific-heat exponent near unity suggests a pressure term proportional to $d\log d$, where $d$ is the distance from the singularity in the transformed variable. In the variable of Eq.~\eqref{eq:map} the singularity lies at $w=-1/\chi$, where $\chi=\xi(1/y_0-\eta)$. We set $y_0=0.2853$ and include a multiple of
\begin{equation}
 L(w)=(1+\chi w)\log(1+\chi w).
 \label{eq:negative}
\end{equation}
For $k\ge2$ its coefficient is $(-\chi)^k/[k(k-1)]$. Increasing $\eta$ from 1 to 1.5 decreases $\chi$ from 0.7310 to 0.5106. The factor $\chi^k$ then suppresses the alternating contribution more rapidly with increasing $k$.

We determine the amplitudes of the five singular terms and $L$ from the last three coefficients and the same matching data. Since $L$ is regular at $w=1$, its value and first two derivatives enter the matching conditions. The subtraction in Eq.~\eqref{eq:tail} applies to $L$ as well. For $\eta=1$, the resulting RMS energy residuals in the ordered phase decrease from $41.23$ through $39.30$, $35.13$, and $29.41$ to $23.28$ in units of $10^{-6}$ [Fig.~\ref{fig:orders}(b)]. At the two odd orders the original approximant with $p=5$ gives $18.78$ and $15.36$ on this scale.

For comparison we returned to the five-term approximant without $L$. To suppress alternation we averaged the coefficient equation at order $k$ with the one at $k-1$, first for $k=n-1$ and then for $k=n$. This cancels a contribution proportional to $(-1)^k$ with constant amplitude. For $n=28$ through 32 the RMS energy residuals in units of $10^{-6}$ are $36.14$, $43.54$, $32.53$, $32.32$, and $22.03$.

\subsection{Closely spaced correction exponents}
\begin{table}[tb]
\caption{Exponents in the ordered phase at $N=23$, $n=32$, $\eta=1$. All lists include shifts $0,\Delta,1$ from $\lambda_0$. The last three columns give the signed prediction error, the RMS energy residual on the five couplings, and the largest magnitude of a singular coefficient in Eq.~\eqref{eq:ansatz}.}
\label{tab:powers}
\begin{ruledtabular}
\begin{tabular}{lrrr}
Extra shifts & $10^8\varepsilon_{n,p}$ & $10^6\,\mathrm{RMS}$ & $\max_j|c_j|$\\\hline
$1+\Delta$ & $-2.038$ & 4.87 & 4.44\\
$1+\Delta,2$ & $-1.048$ & 29.39 & 63.8\\
$2\Delta$ & $-2.556$ & 5.15 & 116\\
$2\Delta,1+\Delta$ & $-1.011$ & 43.00 & 498\\
$2\Delta,1+\Delta,2$ & $-3.236$ & 228.54 & 7276\\
\end{tabular}
\end{ruledtabular}
\end{table}

The square of the leading correction introduces a possible shift $2\Delta=1.0482$, close to the analytic correction at unit shift. We repeated the low-temperature calculation with several choices of exponent while holding the disordered branch fixed (Table~\ref{tab:powers}). At $p=4$ the substitution changes the RMS energy residual little. At $p=5$ the choice with $2\Delta$ predicts the coefficient of order 32 slightly better and gives a larger RMS energy residual. Including all six singular terms raises both errors.

To isolate the effect of the spacing, take the fourth row of Table~\ref{tab:powers} and vary only the shift $1+h$ that replaces $2\Delta$. Put $\lambda_2=\lambda_0+1$ and denote the two coefficients by $c_{\lambda_2},c_{\lambda_2+h}$, now indexed by exponent. Their contribution is
\begin{equation}
 (c_{\lambda_2}+c_{\lambda_2+h})t^{\lambda_2}+h c_{\lambda_2+h}\frac{t^{\lambda_2+h}-t^{\lambda_2}}{h}.
 \label{eq:close}
\end{equation}
As $h\to0$ the quotient tends to $t^{\lambda_2}\log t$. As $h$ decreases from $0.0482$ to $10^{-8}$, the coefficient $c_{\lambda_2+h}$ grows from $498$ to $1.18\times10^9$. The product $h c_{\lambda_2+h}$ approaches $11.7931$ and the RMS residual approaches $44.0202\times10^{-6}$. Solving directly with $t^{\lambda_2}\log t$ at 65 and 90 decimal digits gives the same limiting values to the digits shown.

\subsection{A finite test for positive specific heat}
We test the curvature of each pressure approximant by inspecting its series coefficients. Beyond the order $m$ of the given series ($N$ or $n$), the coefficient of order $k$ is $\sum_j c_jg_k(\lambda_j)$. For $k>m>\lambda_{p-1}$ and $c_0g_k(\lambda_0)>0$ put
\begin{align}
 \omega_j(k)&=\frac{c_jg_k(\lambda_j)}{c_0g_k(\lambda_0)},\qquad
 \mathcal N_-(k)=\sum_{j:\,\omega_j(k)<0}|\omega_j(k)| .
 \label{eq:dominance}
\end{align}
The binomial recurrence gives
\begin{equation}
 \omega_j(k+1)=\frac{k-\lambda_j}{k-\lambda_0}\omega_j(k) .
 \label{eq:recur}
\end{equation}
For $j>0$ the ratio is between zero and one. When $\mathcal N_-(k)<1$ the leading term exceeds the sum of the magnitudes of all negative terms. We call the first such $k>m$ the dominance index. The recurrence preserves the inequality at every subsequent order. We check the finitely many earlier coefficients individually.

The nonconstant input coefficients are positive in $z$. In $w$ the first two vanish and the rest are positive for both values of $\eta$. At high temperature every $z^k$ with $k\ge1$ is convex in $K$. At low temperature, putting $h=1/(1+\eta y)$ gives $w'=-4wh$ and $w''=16wh(2h-1)>0$ since $\eta y_c<1$. Thus every positive power $w^k$ with integer $k\ge1$ has positive second derivative. Termwise differentiation for $0<K<K_{\rm c}$ and $K>K_{\rm c}$ proves $C>0$.

We enclosed each amplitude in an interval using rational bounds and outward rounding at the stated critical parameters. Both branches pass this test for all 140 approximants in Table~\ref{tab:grid} and both pressure approximants in Table~\ref{tab:llqs}. For $p=4$ in the ordered phase the dominance index is always $n+1$. Across the 70 cases with $p=5$ in Table~\ref{tab:grid}, only 14 coefficients need individual checks before the inequality holds.

We treated the displayed critical parameters as rational numbers. In the ordered system the substitution in Eq.~\eqref{eq:transform} places the dependence on $y_c$ in the right-hand side, leaving a rational coefficient matrix. We inverted this matrix exactly and checked the product against the identity. The alternating exponential series through terms 69 and 70 brackets $y_c$ for the inputs used here. For $\log2$ we summed $2\sum_{j=0}^{99}3^{-2j-1}/(2j+1)$ and bounded the remaining terms by a geometric series. All interval operations round the lower bound down and the upper bound up.

Checking Eq.~\eqref{eq:recur} at 86 and 120 decimal places gave the same dominance indices. As a separate test we used the same exponent set in both phases, retaining shifts $0,\Delta$ and choosing two or three from $1,2\Delta,1+\Delta,3\Delta,2$. At $N=23$, $n=28,32$ and $\eta=1,1.5$ these choices give 80 pairs. All passed, with 44 satisfying the dominance condition immediately in both phases. The largest dominance indices were 29 and 440 on the high- and low-temperature sides, respectively. Some pairs also occur in the main comparison.

\subsection{Energy and entropy sum rules}\label{app:sums}
The energy and entropy sum rules used in spin interpolations~\cite{bernu} follow here from the two limits of the pressure. The entropy in units of $k_{\mathrm{B}}$ is $s_{\rm th}=\psi-K E$. From Eq.~\eqref{eq:thermo}, $\partial_K s_{\rm th}=-C/K$ and $\partial_K E=C/K^2$. Both $s_{\rm th}$ and $E$ are continuous across the join, and the specific-heat singularity is integrable. The known terms $\log2+3K^2/2$ at high temperature and $3K+e^{-12K}$ at low temperature fix the limiting values of energy and entropy. Integration gives
\begin{equation}
 \int_0^\infty\frac{C}{K^2}\,\mathrm{d} K=3,\qquad
 \int_0^\infty\frac{C}{K}\,\mathrm{d} K=\log 2 .
 \label{eq:sums}
\end{equation}
For both $p=4$ and 5 the energy $-J E$ increases with temperature and the entropy rises from zero to $k_{\rm B}\log2$ per spin.

\section{Reconstruction of the Pad\'e continuation of the specific heat}\label{app:llqs}
For Table~\ref{tab:llqs} use $v=(\tanh K/\tanh K_{\mathrm{c}})^2$ above the transition temperature and $v=y/y_c$ below it. Define $u=1-(1-v)^\Delta$ and $Y=C/K^2$. Following LLQS~\cite{r19}, we approximate $\partial_vY$ by
\begin{align}
 (1-v)^{1+\alpha}\partial_vY_+&=\Pi_+(u),\nonumber\\
 (1-v)^{1+\alpha}\partial_vY_-&=v^2\Pi_-(u)
 +v^{32}\sum_{j=0}^2 e_j(1-v)^{\beta_j}.
 \label{eq:pade}
\end{align}
Here $\Pi_+$ and $\Pi_-$ are Pad\'e approximants, $Y_+(0)=3$, $Y_-(0)=0$, and $(\beta_0,\beta_1,\beta_2)=(0,\Delta,1)$ for the LLQS choice. The $e_j$ enforce the three matching conditions. For either branch write $Q(v)$ for the right side of Eq.~\eqref{eq:pade}. Subtracting $Q(1)$ before integration gives
\begin{equation}
 Y_{\rm reg}=Y(0)-\frac{Q(1)}{\alpha}
 +\int_0^1\frac{Q(v)-Q(1)}{(1-v)^{1+\alpha}}\,\mathrm{d} v .
\end{equation}
The integral converges because $\Delta>\alpha$. The regular constant of the specific heat is $K_{\mathrm{c}}^2Y_{\rm reg}$. The other two matching conditions follow by integrating $Y$ with respect to $K$ once for $E$ and twice for $\psi$, using the high- and low-temperature limits in Appendix~\ref{app:sums}.

We varied the degree pairs as $[i/(15-i)]$ and $[j/(29-j)]$ for $6\le i\le9$ and $13\le j\le16$. For each of the 16 combinations we used $(\beta_1,\beta_2)=(\Delta,1),(\Delta,2\Delta),(\Delta,1+\Delta),(\Delta,2),(1,2)$ with $\beta_0=0$. Doubling the quadrature resolution and increasing precision from 45 to 65 decimal places changed the energies and specific heats at the comparison points by less than $2\times10^{-19}$ in absolute units. Separately, we checked the changes and extrapolations for the pressure at 55 and 85 decimal places against independent solutions at each order.

\section{Bounds for the square-lattice approximants}\label{app:bounds}

We prove Eqs.~\eqref{eq:pressbounds} and \eqref{eq:ampbounds} in two steps. First we express the decreases in Eq.~\eqref{eq:decreases} as positive integrals. Bounds on the ratios of these integrals then give the sums of the remaining decreases.

\subsection{Integral representation}

Let $X_1$ and $X_2$ be independent random variables with density $1/[\pi\sqrt{x(1-x)}]$ on $(0,1)$. The substitution $x=\sin^2\theta$ gives
\begin{equation}
 \mathbb E[X_1^n]=4^{-n}\binom{2n}{n},\qquad
 q_n=-\frac{\mathbb E[(X_1X_2)^n]}{4n}.
\end{equation}
Here $\mathbb E$ denotes integration with respect to the indicated probability distribution. The density of $u=X_1X_2$ follows by integrating over $X_1$ at $X_2=u/X_1$,
\begin{equation}
 \frac{1}{\pi^2\sqrt u}\int_u^1
 \frac{\mathrm{d}x}{\sqrt{x(1-x)(x-u)}} .
\end{equation}
Setting $x=u+(1-u)s$ and using $|\mathrm{d}u/\mathrm{d}v|=u^2$ for $v=1/u-1$ gives the density of $v$,
\begin{equation}
 g(v)=\frac{\mathbb E[(1+vX_1)^{-1/2}]}{\pi(1+v)},\qquad v\ge0 .
 \label{eq:gv}
\end{equation}
Write $g_p=(-1)^p g^{(p)}$. By the product rule each $g_p$ is a positive linear combination of averages of
\begin{equation}
 (1+v)^{-1-j}X_1^{p-j}(1+vX_1)^{-1/2-p+j}
\end{equation}
for $0\le j\le p$. Denoting each integrand by $f_j$, we have
\begin{equation}
 -(1+v)\frac{f_j^\prime}{f_j}=1+j+(p-j+1/2)\frac{X_1(1+v)}{1+vX_1}.
\end{equation}
The fraction on the right lies between zero and one. Weighting each term by its share of the positive sum gives the same bounds for $g_p$. Hence
\begin{equation}
 g_p>0,\qquad 1\le -(1+v)g'_p/g_p\le p+3/2 .
 \label{eq:slope}
\end{equation}
Also $X_1/(1+vX_1)\le1/(1+v)$ gives $g_p(v)=\mathrm O((1+v)^{-1-p})$ as $v\to\infty$.

For $p\ge0$ and $n>2p$ define
\begin{equation}
 I_{n,p}=\int_0^\infty
 \frac{v^p g_p(v)}{(1+v)^{n-p}}\,\mathrm{d}v .
 \label{eq:integralI}
\end{equation}
We claim that
\begin{equation}
 d^U_{n,p}=-\binom np\varepsilon_{n,p}
 =\frac{I_{n,p}}{4p!(n-p)} .
 \label{eq:decreaseI}
\end{equation}
For $p=0$ we set $d^U_{n,0}=-q_n$, so the result follows from $X_1X_2=(1+v)^{-1}$. For $p\ge1$ the first equality is Eq.~\eqref{eq:U}. On adding the repeated node $p+1$, Eq.~\eqref{eq:difference} gives
\begin{equation}
 \varepsilon_{n,p+1}=\varepsilon_{n,p}
 -\frac{n-2p-2}{n}\varepsilon_{n-1,p}.
\end{equation}
Multiplying by $-(p+1)\binom n{p+1}$ yields
\begin{align}
 (p+1)d^U_{n,p+1}&=(n-p)d^U_{n,p}\nonumber\\
 &\quad-(n-2p-2)d^U_{n-1,p}.
\end{align}
Substitution of Eq.~\eqref{eq:decreaseI} at order $p$ expresses the right-hand side as
\begin{equation}
 \frac{1}{4p!(n-p-1)}
 \int_0^\infty g_p(v)\frac{\mathrm{d}}{\mathrm{d}v}
 \frac{v^{p+1}}{(1+v)^{n-p-1}}\,\mathrm{d}v .
\end{equation}
For $n>2(p+1)$ both boundary terms vanish. Integration by parts and $-g'_p=g_{p+1}$ now give Eq.~\eqref{eq:decreaseI} at $p+1$. By Eq.~\eqref{eq:V}, $d^V_{n,p}=p(n-p)d^U_{n,p}$, proving positivity of both decreases for $p\ge1$.

\subsection{Ratios and tail sums}

Fix $p\ge1$, abbreviate $I_{m,p}$ to $I_m$, and put $W(v)=v^p g_p(v)/(1+v)^{m-p}$. Integrating the derivative of $vW(v)$ over $v\ge0$ gives
\begin{align}
 (p+1)I_m&=\int_0^\infty W(v)\frac{v}{1+v}\nonumber\\
 &\quad\times\left[m-p-(1+v)\frac{g'_p(v)}{g_p(v)}\right]\mathrm{d}v .
\end{align}
The integral of $W(v)v/(1+v)$ is $I_m-I_{m+1}$. Inserting Eq.~\eqref{eq:slope} and rearranging gives
\begin{equation}
 \frac{m-2p}{m-p+1}\le
 \frac{d^V_{m+1,p}}{d^V_{m,p}}=\frac{I_{m+1}}{I_m}
 \le\frac{m-p+1/2}{m+3/2}.
 \label{eq:ratioB}
\end{equation}
Multiplication by $(m-p)/(m-p+1)$ and a slight relaxation of both bounds give
\begin{equation}
 \frac{m-2p-1}{m-p+1}\le
 \frac{d^U_{m+1,p}}{d^U_{m,p}}\le\frac{m-p}{m+2}.
 \label{eq:ratioD}
\end{equation}

For either sequence of decreases $d_m$, write an upper bound on $d_{m+1}/d_m$ as $(m-a)/(m-a+b+1)$ with $b>0$. Then
\begin{equation}
 b d_{m+1}\le(m-a)d_m-(m+1-a)d_{m+1}.
\end{equation}
A lower bound reverses this inequality. In both cases $m d_m\to0$ by the estimate on $\varepsilon_{m,p}$ preceding Eq.~\eqref{eq:sqrates}. Summing from $m=n$ to infinity gives $(n-a)d_n/b$ as a bound on $\sum_{m>n}d_m$ in the same direction. With the limits in Eq.~\eqref{eq:sqrates}, Eqs.~\eqref{eq:ratioB} and \eqref{eq:ratioD} give Eqs.~\eqref{eq:ampbounds} and \eqref{eq:pressbounds}, respectively.

\end{document}